\documentclass[acmsmall,screen,nonacm]{acmart}
\usepackage{amsmath}
\usepackage{array,booktabs,calc,tabularx}
\usepackage{seqsplit}
\usepackage{float}
\usepackage{wrapfig}
\usepackage{needspace}
\usepackage{algorithm}
\usepackage{placeins}
\makeatletter
\AtBeginEnvironment{wrapalgorithm}{\let\@vspace\@vspace@orig\let\@vspacer\@vspacer@orig}
\AtBeginEnvironment{wrapfigure}{\let\@vspace\@vspace@orig\let\@vspacer\@vspacer@orig}
\AtBeginEnvironment{wraptable}{\let\@vspace\@vspace@orig\let\@vspacer\@vspacer@orig}
\makeatother

\usepackage{flafter}
\authorsaddresses{%
  Authors' Contact Information:
  Yuesong Feng, Shanghai Jiao Tong University, China,
  \href{mailto:yuesong-feng@sjtu.edu.cn}{yuesong-feng@sjtu.edu.cn};
  Haoran Ding, Massachusetts Institute of Technology, USA,
  \href{mailto:haorand@mit.edu}{haorand@mit.edu}
}
\begin{document}
\raggedbottom
\title[Codit-Bench]{Codit-Bench --- Can Large Language Models Find Bugs\texorpdfstring{\\}{ }in Code Auditing?}
\author{Yuesong Feng}
\affiliation{%
  \department{Institute of Parallel and Distributed Systems}
  \institution{Shanghai Jiao Tong University}
  \city{Shanghai}
  \country{China}
}
\author{Zheng Zhang}
\affiliation{%
  \department{Institute of Parallel and Distributed Systems}
  \institution{Shanghai Jiao Tong University}
  \city{Shanghai}
  \country{China}
}
\author{Haoran Ding}
\correspondingauthor
\affiliation{%
  \institution{Massachusetts Institute of Technology}
  \city{Cambridge}
  \state{Massachusetts}
  \country{USA}
}
\begin{abstract}
Large language models (LLMs) are increasingly used in code auditing, yet
their ability to find unknown bugs remains insufficiently evaluated.
Existing benchmarks emphasize fixing known
bugs, reviewing code changes, or exposing bugs through execution and repair.
We introduce Codit-Bench to evaluate models' ability to find bugs in code auditing.
An automated pipeline converts real GitHub issues
and linked pull requests into tasks with code scopes, behavioral specifications, and
hidden ground truth. Each scope focuses analysis on a compact call graph retaining the bug's
causal chain. Each specification supplies the expected behavior and domain knowledge needed to find
the bug.
Models find bugs through static reasoning, inspecting the repository
with read-only tools without execution feedback. A task passes when a prediction identifies the
faulty functions and its explanation semantically matches the root cause in the ground truth.
Codit-Bench contains 516 tasks
from 39 repositories. Evaluating 11 LLMs shows that current models remain weak
at finding bugs: the average pass rate is only 25.83\%
(12.02\%--48.06\% across models).
In a paired comparison, bug-fixing pass rates exceed
bug-finding pass rates by about 50 percentage points, suggesting that finding
unknown bugs is more difficult than fixing known ones.
Trace analyses show that models usually read the buggy
code but fail to recognize its incorrect behavior, especially when triggers
combine multiple conditions.
\end{abstract}
\maketitle

\noindent\textbf{Artifacts:}
\href{https://huggingface.co/datasets/FM-Agent/Codit-Bench}{Dataset}
\enspace\textperiodcentered\enspace
\href{https://github.com/fmagent-project/Codit-Bench}{Code}
\enspace\textperiodcentered\enspace
\href{https://fm-agent.ai/codit_bench}{Web}\par

\section{Introduction}\label{introduction}

Large language models (LLMs) are increasingly used to build complex software
systems, so auditing the generated code has become more important.
Human auditing struggles to keep pace for two reasons.
Auditors may lack detailed knowledge of the design and implementation of
model-generated systems, and code generation is much faster than manual review.
Recent work therefore explores LLM-based code auditing to find software
bugs automatically
\citep{wang2024llmdfa,li2025iris,guo2025repoaudit,guo2026bugscope,zheng2025rfcaudit,chen2025linebreaker,li2024llift,lin2026specauditor}.
That work raises a question: \textbf{Can LLMs find bugs in code auditing?}

Existing code auditing benchmarks mostly review changes: they focus on understanding 
code changes and ask models to identify bugs
introduced by the modifications \citep{zeng2026swrbench,zhang2026aacrbench,pereira2026crbench,zheng2026mcrbench}.
Other benchmarks require models to find and fix bugs through
code exploration and execution \citep{lieret2026swesweep,yao2026sweeperbench,li2026activeswe}.
Their scores reflect a combination of repository exploration, program
execution, bug finding, and bug fixing.
These gaps motivate a benchmark that directly evaluates LLMs' ability
to find bugs in code auditing.

Building this evaluation addresses three challenges.
First, the model's analysis scope should stay bounded while retaining the call
paths needed to reason about how a bug is triggered.
Open-ended bug finding across an entire repository would make evaluation slow and costly.
Second, some bugs are not discoverable from the buggy codebase alone
\citep{lieret2026swesweep}. Tasks should therefore supply the expected behavior,
system semantics, and domain knowledge that models need, without revealing
the bug itself.
Third, the benchmark should support automated task construction from recently
fixed real-world bugs, with validated ground truth and a reliable way to check whether 
a prediction identifies the target bug and correctly explains its root cause.

We introduce the \textbf{Co}de Au\textbf{dit} \textbf{Bench}mark (\textbf{Codit-Bench}) to evaluate LLMs' ability to find bugs
within a supplied code scope and behavioral specification.
A function-level call graph bounds the analysis scope yet retains the bug's
causal chain, and repository-level inspection keeps broader context available.
The call graph is constructed by propagating bug-triggering conditions backward using Hoare-style reasoning. 
The behavioral specification makes the target bug discoverable by providing expected behavior.
An automated pipeline converts real GitHub issues and linked pull requests (PRs) into tasks.
We build 516 tasks from 39 repositories.
Evaluation checks predicted function sets and uses an LLM-as-a-Judge
procedure to match root-cause explanations against ground-truth bugs.
The judges show high agreement across different models and with human assessments.

We evaluate 11 LLMs and report the main findings.
First, bug finding remains challenging even with supplied scopes and
behavioral specifications: no model passes more than half the tasks, and the
average pass rate is 25.83\%.
Second, finding unknown bugs is more difficult than fixing known ones.
Third, there is a large gap between reading buggy code and recognizing
incorrect behavior, and constructing trigger conditions is harder
than explaining root causes.
Fourth, stronger models more often
infer non-obvious boundary conditions, trace state across functions, connect
code behavior to system and domain semantics, and construct concrete
counterexamples.
Fifth, models often miss bugs because they overlook combinations of
trigger conditions, trace downstream effects incompletely, or consider but
fail to report near-correct candidates.

Our main contributions are as follows:
\begin{enumerate}
\item \textbf{Benchmark.} We introduce Codit-Bench to evaluate bug finding in
code auditing with bounded code scopes and behavioral specifications.
\item \textbf{Automated construction pipeline.} We develop an automated
pipeline that converts real GitHub issues and linked pull requests into evaluation tasks.
\item \textbf{Study.} We evaluate 11 LLMs, compare bug finding with bug
fixing, and trace where runs fall short from code inspection to final
prediction. We also analyze reasoning patterns in passing and failing runs.
\end{enumerate}

\FloatBarrier
\section{Related Work}\label{related-work}

\subsection{LLM-Based Code Auditing}

Research on LLM-based code auditing has explored how to navigate codebases,
integrate static analysis, and use domain knowledge to guide bug
finding. RepoAudit explores repository code on demand and validates candidate
findings \citep{guo2025repoaudit}. LLift combines static analysis with LLMs to
detect use-before-initialization bugs in the Linux kernel \citep{li2024llift}.
BugScope learns reusable auditing guidelines from examples \citep{guo2026bugscope}.
RFCAudit checks protocol implementations against RFC specifications
\citep{zheng2025rfcaudit}, while SpecAuditor derives audit specifications from prior bug
fixes and project documentation \citep{lin2026specauditor}.

\subsection{Benchmarks for LLMs in Software Engineering}

\textbf{Bug fixing.}
SWE-bench, its Verified subset, and SWE-Bench Pro ask models to produce
code patches that address a supplied issue report or task description
\citep{jimenez2024swebench,openai2024swebenchverified,deng2025swebenchpro}.
DebugBench and Defects4C evaluate repairs of bugs in LeetCode
solutions and real bugs in C/C++ functions, respectively
\citep{tian2024debugbench,wang2025defects4c}.
These benchmarks evaluate a model's ability to fix known bugs, leaving open how well it can find unknown ones.

\begin{table}[!htb]
\centering
\small
\setlength{\tabcolsep}{3pt}
\caption{Representative benchmarks by task type.}\label{tbl:benchmark-categories}
\begin{tabular}{@{}>{\raggedright\arraybackslash}p{(\linewidth - 6\tabcolsep) * \real{0.25}}
>{\raggedright\arraybackslash}p{(\linewidth - 6\tabcolsep) * \real{0.75} - 159pt}
>{\raggedright\arraybackslash}p{86.5pt}
>{\raggedright\arraybackslash}p{72.5pt}@{}}
\toprule
Representatives & Task type & Input & Output \\
\midrule
SWE-bench; DebugBench; Defects4C \citep{jimenez2024swebench, tian2024debugbench, wang2025defects4c} & \textbf{Bug fixing:} resolve a bug with a bug report & Bug report and buggy codebase & Code patch to fix\newline the bug \\
PrimeVul; JITVul; SecVulEval \citep{ding2025vulnerabilitydetection, yildiz2025practicalvulnerabilitydetection, ahmed2025secvuleval} & \textbf{Vulnerability detection:} identify CWE/CVE & Codebase and security context & Vulnerability labels or explanations \\
SWR-Bench; CR-Bench; AACR-Bench \citep{zeng2026swrbench, zhang2026aacrbench, pereira2026crbench} & \textbf{Code review:} identify issues in a code change  & Code change and issue context & Review comments on the code change \\
TestExplora; SWE-sweep;\newline Active-SWE \citep{liu2026testexplora, lieret2026swesweep, li2026activeswe} & \textbf{Exec-based bug discovery:} find bugs via tests or fixes & Codebase, runtime, task context & Bug-revealing tests or repair patches \\
\textbf{Codit-Bench (ours)} & \textbf{Bug finding in code auditing:} analyze code without execution & Codebase, call graph, specification & Faulty functions and root causes \\
\bottomrule
\end{tabular}
\end{table}

\textbf{Security vulnerability detection.}
Vulnerability benchmarks assess security risks through tasks ranging from
classification to root-cause explanation and executable exploit validation.
PrimeVul and JITVul evaluate vulnerability recognition and discrimination
between vulnerable and patched functions \citep{ding2025vulnerabilitydetection,yildiz2025practicalvulnerabilitydetection};
others extend the evaluation to explanation, consistency, robustness, fine-grained
localization, external knowledge, and execution-based validation in deployed
systems
\citep{ullah2024securityvulnerabilities,wang2025securemind,ahmed2025secvuleval,sun2024llm4vuln,zhang2025bountybench}.
These benchmarks primarily focus on security vulnerabilities and provide
limited coverage of general bugs.

\textbf{Code review.}
SWR-Bench, AACR-Bench, CR-Bench, CodeFuse-CR-Bench, and MCR-Bench organize
code review tasks around pull requests or code differences, covering
maintainability concerns, changes without annotated issues, and bugs
introduced by modifications
\citep{zeng2026swrbench,zhang2026aacrbench,pereira2026crbench,guo2025codefusecrbench,zheng2026mcrbench}.
These benchmarks focus on models' understanding of a code change,
and do not assess whether models can find bugs directly in a codebase.

\textbf{Execution-based bug discovery.}
These benchmarks assess whether models can expose bugs through generated tests or interactive exploration,
sometimes followed by bug fixing.
TestExplora, Lisa-Bench, SWT-Bench, and GBQA measure whether a model can generate reproducible tests or invariant
assertions to expose bugs, without requiring models
to identify the faulty code or explain why it fails
\citep{liu2026testexplora,yang2026invarianttesting,mundler2024swtbench,jiang2026gbqa}.
Active-SWE and SWEeper-Bench use tests to validate patches that models produce after investigating a specified part of the software \citep{li2026activeswe,yao2026sweeperbench}.
SWE-sweep asks models to find and fix bugs across an entire repository \citep{lieret2026swesweep}.
This setting is costly because models may examine many functions they suspect which are unrelated to the target bugs.
The score mixes repository exploration, repair, and execution, so it does not measure static bug finding directly.
Selecting historical snapshots with many coexisting bugs makes it hard to incorporate recent issues, leaving a risk of data contamination.

Taken together, these benchmarks leave a gap in evaluating LLMs' ability to find bugs in code auditing. Codit-Bench
addresses this gap by evaluating bug finding through static code analysis.

\section{Codit-Bench}\label{codit-bench}

Codit-Bench evaluates models' ability to identify and explain bugs under a supplied analysis scope and behavioral specification.
Section~\ref{task-definition} defines the benchmark task, including inputs, outputs, and success
conditions; Section~\ref{benchmark-construction} describes the automated pipeline for converting real-world
issue/PR pairs into tasks; Section~\ref{dataset-characteristics}
characterizes the initial version of the dataset.

\subsection{Task Definition}\label{task-definition}

Each Codit-Bench task is represented as
\(\mathcal{T}=(C,G,S;Y)\),
where $C$ is a codebase containing the target bug, $G$ bounds the
analysis scope, $S$ is a specification, and $Y$ is hidden ground truth.
The call graph $G=(V,E)$ contains function nodes $v\in V$.
An edge $(u,c,v)\in E$ indicates that function $u$ calls function $v$
at callsite $c$.
The specification $S$ describes expected behavior and provides 
system semantics and domain knowledge.
The hidden ground truth $Y$ records the faulty functions, the bug's trigger
conditions, root cause, and impact.

\begin{figure}[H]
\centering
\captionsetup{font=footnotesize}
\includegraphics[width=\linewidth]{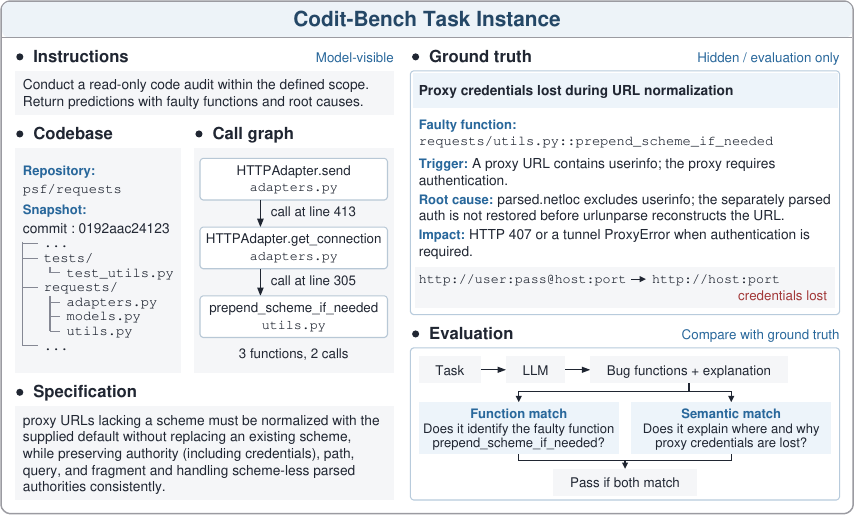}
\caption{A task from Codit-Bench.}
\label{fig:task-card}
\Description{A compact task card with instructions, the buggy Requests snapshot,
the complete three-function call graph with callsite lines, a behavioral specification excerpt,
and hidden ground truth identifying proxy credentials lost during URL reconstruction.
An evaluation flowchart shows an LLM predicting faulty functions and a bug description.
The prediction passes only when both the function set and the description match the ground truth.}
\end{figure}

The model inspects the buggy snapshot with read-only tools for file reading
and code search. 
The call graph defines the analysis scope and restricts predictions to functions in the graph.
The model may inspect code outside the graph to understand dependencies
and necessary context.
The target issue, fixed version, Git history, and external web search are
unavailable to the evaluated model.

The prediction list~\mbox{\(\hat{Y}=[(F_1,d_1),\ldots,(F_m,d_m)]\)} is returned
by the model, with each prediction consisting of faulty
functions $F_i\subseteq V$ and a description $d_i$.
The number of predictions is $m$, which may be zero.
A directly faulty function contains a faulty operation that causes the target bug.
Each description must specify the trigger conditions, directly faulty
operation, and root cause, linking a code location to concrete bug behavior.
Section~\ref{evaluation-metrics} defines how we evaluate the prediction list.
Figure~\ref{fig:task-card} illustrates these inputs and hidden ground truth
using a real benchmark task.

\FloatBarrier
\subsection{Benchmark Construction}\label{benchmark-construction}

\begin{figure}[!htb]
\centering
\includegraphics[width=\linewidth]{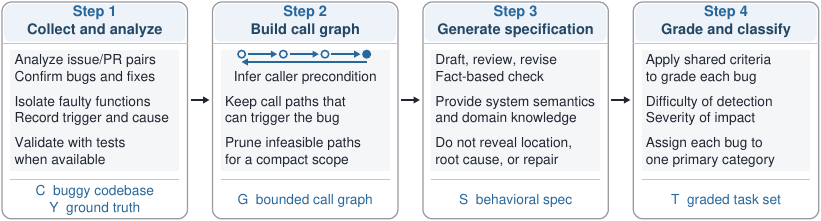}
\caption{The four stages of Codit-Bench construction.}
\label{fig:benchmark-construction}
\Description{Four stages construct the benchmark. First, analyze issue--PR
pairs to confirm bugs and fixes, identify faulty functions, and record ground
truth, using tests when available. Second, infer caller preconditions backward
to retain causal call chains and prune infeasible paths. Third, draft a
behavioral specification from the fixed code, perform independent fact-based
checks, and revise to provide the system semantics and domain knowledge
needed to find the bug without revealing its location, root cause, or fix.
Fourth, grade difficulty and criticality using a shared rubric and assign
one primary bug category.}
\end{figure}

The automated pipeline converts an issue and its linked pull request into a
benchmark task. It analyzes the bug, builds a bounded call graph, generates a
behavioral specification, and grades and classifies the bug.
Figure~\ref{fig:benchmark-construction} summarizes these four stages.

\subsubsection{Step 1: Collect and analyze}\label{construction-collect}

The pipeline starts with an issue and its linked pull request. It defines the
first parent of the pull request's first commit as the buggy revision and
collects the issue description, pull request commits, and relevant discussion
comments for analysis.

An LLM checks that the issue describes a real bug, that the
pull request fixes it, and that the evidence supports a root-cause explanation.
For each candidate that passes the checks, the pipeline identifies the fixing commit and
compares it with the buggy revision. The model examines each changed function and 
labels it as faulty if its changes directly address the root cause of the target bug. 
For each faulty function, the model then records the inputs and program states required
to trigger the bug. The ground truth records these preconditions alongside
the faulty functions, the bug's symptoms and impact, expected behavior,
trigger conditions, and root cause.

If the pull request includes unit tests for the target bug, the pipeline can 
use thoes tests to validate the fixing commit and faulty functions
identified by the LLM.
At the buggy commit, PASS\_TO\_PASS (P2P) tests pass and FAIL\_TO\_PASS
(F2P) tests fail; at the fixing commit, both tests pass, indicating that
the LLM-identified fixing commit is correct. After reverting 
only the changes of the identified faulty functions, P2P tests keep passing while F2P tests fail
again, reproducing the bug and indicating that the LLM's faulty-function
analysis is correct.

\subsubsection{Step 2: Build a bounded call graph}\label{construction-graph}

A bounded call graph defines the analysis scope for each task and restricts predictions to functions in the graph.
It should be self-contained, including directly faulty functions
and the causal chain through which trigger conditions propagate.
It should also remain compact by excluding unrelated call paths that add analysis noise.
A fixed $k$-hop neighborhood can omit necessary causal paths or include
unrelated branches, since graph distance does not capture bug-triggering conditions
\citep{phan2025repohyper,ouyang2025repograph}.
Direct LLM generation lacks an explicit criterion for selecting relevant
call paths and can omit valid paths or introduce nonexistent ones
\citep{venkatesh2025callgraph,guo2025repoaudit}.
We instead combine deterministic methods with LLM reasoning,
propagating trigger conditions backward from faulty functions to upstream callers.

Our insight comes from Hoare logic.
A Hoare triple $\{P\}\,C\,\{Q\}$ states that executing program fragment
$C$ from a state satisfying $P$ establishes $Q$ upon termination.
The weakest precondition $wp(C,Q)$ is the least restrictive condition on the state
before $C$ that guarantees that $C$ terminates in a state satisfying $Q$
\citep{dijkstra1975guarded}.
The sequential-composition rule connects adjacent fragments:
\[
\frac{\{P\}\,C_1\,\{R\}\qquad\{R\}\,C_2\,\{Q\}}
     {\{P\}\,C_1;C_2\,\{Q\}}.
\]
Working backward from $Q$, we derive the intermediate condition
$R=wp(C_2,Q)$ and then the entry condition $P=wp(C_1,R)$:
\[
wp(C_1;C_2,Q)=wp(C_1,wp(C_2,Q)).
\]
Applied repeatedly, this identity is what allows preconditions to propagate
backward across multiple callsites.
Prior work explores LLM-based Hoare-style reasoning, including reasoning
over natural-language specifications \citep{ding2026fmagent} and backward
weakest-precondition inference \citep{king2025neuroinv}.
Building on this reasoning pattern, we express bug-triggering conditions
in natural language and infer upstream preconditions.
The resulting condition-propagation paths define the bounded call graph.

We treat bug triggering as postcondition $B$.
Thus, $\{P\}\,C\,\{B\}$ states that executing $C$ from an entry state
satisfying $P$ reaches a state that triggers the bug.
For an edge $(u,c,v)$, let $B_v$ denote the trigger precondition at the
entry of callee $v$.
This condition comes from Step~1's analysis or backward propagation
from a downstream path.
$B_v$ is the precondition of $v$'s code, and also the postcondition
that the caller's code up to $c$ must establish.
Let $C(u\xrightarrow{c}v)$ denote the fragment from the entry of $u$
to the call of $v$ at $c$.
Backward reasoning then takes the form
\[
  \{P_u\}\;C(u\xrightarrow{c}v)\;\{B_v\}.
\]
The model infers $P_u$, the weakest caller-entry condition needed
to reach this callsite and establish $B_v$, which triggers the bug.
Algorithm~\ref{alg:graph-construction} describes how to construct the bounded call graph.

\begin{wrapalgorithm}{R}{0.45\textwidth}
\caption{Call graph construction.}
\label{alg:graph-construction}
\small
$\begin{array}{@{}l@{}}
\textbf{Input: } \text{codebase } C, \text{faulty functions } F, \\
\qquad \quad preconditions\ B_f:f\in F \\
\textbf{Output: } \text{call graph} \\
G\leftarrow\operatorname{CodeGraph}(C,F) \\
W\leftarrow\operatorname{Queue}([([f],B_f)\ \text{for } f\in F]) \\
A\leftarrow\varnothing \\
\textbf{while } W\text{ is not empty }\textbf{ do} \\
\quad(p,\phi)\leftarrow W.\operatorname{dequeue}() \\
\quad v\leftarrow p.\operatorname{first}() \\
\quad I\leftarrow\operatorname{Incoming}(G,v) \\
\quad\textbf{if }\phi=\mathrm{false}\textbf{ then} \\
\qquad\textbf{continue} \\
\quad\textbf{if }\phi=\mathrm{true}\ \textbf{or }v\in p.\operatorname{tail}()\ \textbf{or }I=\varnothing\textbf{ then} \\
\qquad A\leftarrow A\cup\{p\} \\
\qquad\textbf{continue} \\
\quad\textbf{for each }e\in I\textbf{ do} \\
\qquad\psi\leftarrow\operatorname{ReasonWP}(C,e,\phi) \\
\qquad W.\operatorname{enqueue}(p.\operatorname{prepend}(e),\psi) \\
\textbf{return }\operatorname{MergePaths}(A)
\end{array}$
\end{wrapalgorithm}

Given the buggy repository, faulty functions, and their trigger
preconditions, CodeGraph extracts a call graph ending at the faulty functions.
Starting from their preconditions, the algorithm traverses call
relationships backward.
At each callsite, an LLM reasons over arguments, states, assignments, and
control flow to infer the caller's weakest entry precondition, which must
ensure satisfaction of the callee's trigger condition.
A false condition means that no caller-entry state can trigger the bug
along that path, so the candidate path is discarded.
A true condition means that entering the current caller suffices to trigger the bug without
additional conditions, so the path is retained and traversal stops.
Otherwise, traversal continues with the inferred condition until no upstream
caller remains or a function repeats along the path.
A function without an upstream caller becomes the
entry of that call chain, and its remaining precondition describes the
inputs and state required to trigger the bug through that entry.
Different callsites and paths are analyzed independently, and the final graph
is the union of nodes and edges from all retained paths.

\subsubsection{Step 3: Generate behavioral specifications}\label{construction-specification}

Behavioral specifications must satisfy two properties.
(1) Expected behavior and context.
A specification describes the scoped functions' expected behavior, 
including their responsibilities and roles in the system. It
provides the system semantics and domain knowledge needed to find the bug.
(2) Non-leakage.
A specification must not reveal the bug's location, root cause, or fix.

Direct LLM generation is subject to hallucinations and model biases \citep{huang2025hallucination}.
Prior work explores checking generated content against reference facts
\citep{zheng2023judging,badshah2025reference,min2023factscore},
and shows that fact-based matching achieves closer
agreement with human judgments \citep{zeng2026swrbench}.

These findings motivate our generate--review--revise process.
A generation model drafts the specification from the fixed codebase, without access to the bug description or buggy code.
It uses documentation and interface definitions to describe
the scoped functions' behavior and explain the relevant system
and domain concepts.
An independent review model checks each property using the buggy codebase and 
bug description, and provides a pass/fail decision with supporting evidence.
If any property fails, a revision model uses the review feedback to make only the necessary changes.
The review and revision steps repeat until these properties are satisfied.

\subsubsection{Step 4: Grade and classify}\label{construction-grading}

Grading and classification help us interpret model performance at the task level
and filter newly collected bugs in future updates.
Difficulty measures how hard a bug is to identify, criticality measures the
consequences of the bug, and category shows how models perform on
different types of bugs.

We define four dimensions each for difficulty and criticality.
The pipeline uses the issue, linked pull request, and bug description to assign
a grade on each dimension. Under a common rubric, low, medium, and high
correspond to grades of 1, 2, and 3, respectively. Each grade is justified
with evidence. Table~\ref{tab:defect-grading-dimensions} lists the core criteria.

One primary category is assigned to each bug using the evidence from the ground truth.
We adapt existing classification frameworks from prior works and extend them
\citep{beller2014modern,fregnan2022evolution,zeng2026swrbench,zheng2026mcrbench}.
Table~\ref{tab:bug-categories} defines the eight categories.

\begin{table}[!htb]
\centering
\footnotesize
\setlength{\tabcolsep}{3pt}
\renewcommand{\arraystretch}{1.12}
\begin{minipage}[t]{0.48\linewidth}
\vspace{0pt}
\caption{Difficulty and criticality dimensions.}
\label{tab:defect-grading-dimensions}
\begin{tabular}{@{}>{\raggedright\arraybackslash}p{0.23\linewidth}>{\raggedright\arraybackslash}p{\dimexpr0.77\linewidth-6pt\relax}@{}}
\toprule
Dimension & Core criterion \\
\midrule
Path reachability & Difficulty of reaching the faulty code from system or test entry points. \\
Trigger conditions & Restrictiveness of conditions needed to trigger an error once the code is reached. \\
Error observability & Difficulty of obtaining observable evidence after an error is triggered. \\
Reasoning complexity & Knowledge and reasoning needed to identify and explain the bug. \\
\midrule
Functional damage & Severity of functional impairment caused by the bug. \\
Functional importance & Importance of affected assets, functions, and business responsibilities. \\
Impact\newline scope & Breadth of effects on users, data, and systems. \\
Recovery cost & Time and resources needed to recover and address residual effects. \\
\bottomrule
\end{tabular}
\end{minipage}\hfill
\begin{minipage}[t]{0.48\linewidth}
\vspace{0pt}
\caption{Bug categories.}
\label{tab:bug-categories}
\setlength{\defaultaddspace}{\dimexpr(\aboverulesep+\lightrulewidth+\belowrulesep)/7\relax}
\begin{tabular}{@{}>{\raggedright\arraybackslash}p{0.23\linewidth}>{\raggedright\arraybackslash}p{\dimexpr0.77\linewidth-6pt\relax}@{}}
\toprule
Category & Description \\
\midrule
Interface & API or component contract errors involving parameters, returns, protocols, or callers. \\
\addlinespace
Logic & Incorrect algorithms, business rules, control flow, computation, or iteration. \\
\addlinespace
Resource & Variable, resource, or state errors involving ownership and release. \\
\addlinespace
Check & Missing or incorrect validation of inputs, boundaries, preconditions, or errors. \\
\addlinespace
Support & Faulty interactions with external systems, dependencies, or platforms. \\
\addlinespace
Performance & Excessive computation, latency, or resource use despite correct results. \\
\addlinespace
Security & Access-control, injection, disclosure, integrity, or availability violations. \\
\addlinespace
Concurrency & Race, deadlock, atomicity, visibility, or ordering errors in concurrent operations. \\
\bottomrule
\end{tabular}
\end{minipage}
\end{table}

\FloatBarrier
\subsection{Dataset Characteristics}\label{dataset-characteristics}

\begin{figure}[!htb]
\centering
\includegraphics[width=\linewidth]{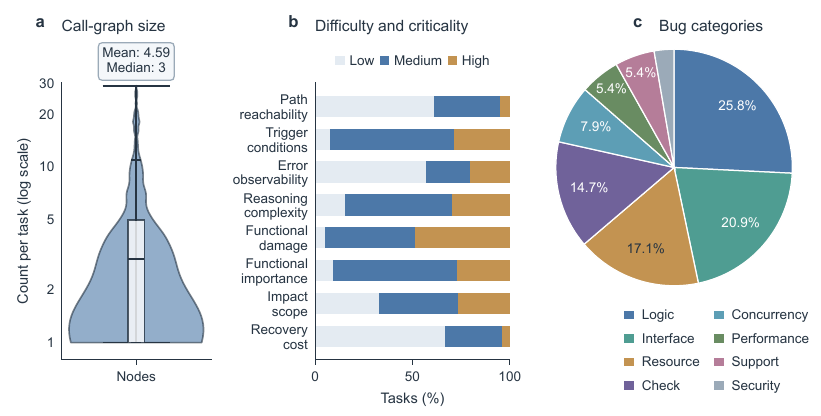}
\caption{Codit-Bench dataset characteristics.}
\label{fig:dataset-characteristics}
\Description{Three panels show call-graph node counts on a logarithmic axis with their mean and median, distinct difficulty and criticality profiles,
and a pie chart of eight bug categories dominated by Logic, Interface, and Resource.}
\end{figure}

The initial Codit-Bench dataset contains 516 bug-finding tasks from 39
repositories. The tasks draw on SWE-bench Verified, SWE-Bench Pro, and recent
issues in other popular repositories.
SWE-bench Verified provides human-validated issues, and SWE-Bench Pro
targets more challenging tasks
\citep{openai2024swebenchverified,deng2025swebenchpro}.
Their public availability enables comparisons with other studies \citep{zeng2026swrbench}.
The dataset includes repositories such as Django, DuckDB, SymPy, Matplotlib,
Kubernetes, and Redis, and covers Python, Go, C++, C, TypeScript, Java, and Rust.
Figure~\ref{fig:dataset-characteristics} summarizes call-graph size,
difficulty and criticality ratings, and bug categories.

The supplied scopes are typically small but retain multi-function context
(Figure~\ref{fig:dataset-characteristics}(a)). Call graphs have a mean of
4.59 nodes and a median of 3 nodes. The mean edge count is 3.84, and
the 90th percentile is 11 for both nodes and edges. In total, 355 tasks
(68.8\%) contain multiple functions and
210 (40.7\%) span multiple files. Most targets have one directly faulty
function, although 144 tasks (27.9\%) have more than one. Behavioral
specifications have a median length of 66 whitespace-delimited words.

Nearly a third of the tasks (29.7\%) receive a high reasoning complexity
rating. Low ratings are most common for path reachability (61.0\%) and
error observability (57.0\%). For criticality, 48.6\% of tasks receive a high
functional damage rating, while the most common ratings for impact scope and
recovery cost are medium and low, respectively
(Figure~\ref{fig:dataset-characteristics}(b)).

The dataset spans eight bug categories (Table~\ref{tab:bug-categories}), with
Logic, Interface, and Resource together accounting for 63.8\% of tasks
(Figure~\ref{fig:dataset-characteristics}(c)).

\FloatBarrier
\section{Evaluation Methodology}\label{evaluation-methods}

\subsection{Experimental Protocol}\label{experimental-protocol}

We evaluate bug finding through read-only code inspection. Each task provides
the buggy codebase, task instructions, a bounded call graph, and a behavioral
specification. Models must read the functions in the call graph and may
inspect other files for context. Each run allows up to 50 agent steps. The
protocol prohibits code modification, program execution, network access, and
access to commit history or bug-fixing materials.

All models run in a modified mini-swe-agent~\citep{yang2024sweagent,lieret2025minisweagent}
with the same prompts, interaction loop, file-reading and code-search tools,
and output format. We do not use coding
agents such as Codex~\cite{openaindcodexcli} and
Claude Code~\cite{anthropicndclaudecode} because they may add skills, analysis features,
or model-specific optimizations that influence performance.

Each model returns a list of zero or more predictions, each describing one
bug. A prediction may specify the faulty functions, trigger conditions,
faulty operations, root cause, and impact. The agent records token usage,
tool calls, and model logs for subsequent behavioral analysis.

\FloatBarrier
\subsection{Evaluation Procedure and Metrics}\label{evaluation-metrics}

\textbf{Judge method.}
The evaluation combines function matching and semantic matching.
A prediction is a function match if its set of faulty functions exactly matches the ground-truth set.
For semantic matching, judges check whether the prediction agrees with
the ground truth on the trigger conditions, faulty operation, and root cause.
Correct explanations can use different wording, which lexical similarity
metrics such as BLEU may not adequately recognize \citep{jiang2025codereviewgeneration}, so we use
LLM-as-a-Judge for semantic judgment \citep{gu2026llmasajudge}.
Prior work suggests that decisions grounded in explicit facts are more reliable than subjective scoring or ranking \citep{zeng2026swrbench,shi2025positionbias,thakur2025judgingthejudges}, 
so judges check facts about the root cause rather than assigning a subjective quality score.

\textbf{Judge agreement and human verification.}
To assess judge consistency, we use three different models to independently
perform the same semantic matching. The judges agreed unanimously in 4,060  (98.09\%) of the 4,139 runs
we checked and split two-to-one in the remaining 79 (1.91\%),
showing high consistency across models.

To verify the judges' decisions, we randomly sampled 20 tasks. Across the
11 models, the judges unanimously labeled 86 predictions as semantic
matches and 82 as mismatches. Two human experts, each with three years of
software development experience, compared these predictions
with the ground truth, and agreed with every unanimous judgment.
For non-unanimous judges, we reviewed 30 of the 79 predictions with
two-to-one votes. We agreed with the majority
in 24 cases (80\%) and with the minority in 6 (20\%).

These results support the reliability of LLM-based judging for semantic
matching on our benchmark. We adopt multi-model voting to determine the
semantic judgment for each prediction. Three different models independently 
judge each prediction under the same criteria. A prediction is a
\emph{semantic match} if at least two judges vote match and a
\emph{semantic mismatch} otherwise.

\textbf{Test-based validation of semantic matches.}
To further assess the reliability of our semantic judgments, we tested
whether matched reports provided enough information to generate executable
regression tests that reproduce the reported bugs.
We selected tasks that DeepSeek-v4.1-Flash passed in the main run
(Section~\ref{main-results}) and for which a test environment was available.
For each task, the same model generated a test using
the judge-matched bug report and the buggy codebase. 
Then we ran the test on the buggy and fixed codebases respectively.

On 82.5\% of the tasks, all generated tests met the fail-to-pass
(F2P) criterion: they failed on the buggy codebase and passed on the fixed codebase.
On 88.8\% of the tasks, at least one test met the F2P criterion.
For the tasks without full F2P, our manual review found only one incorrect
semantic match. The remaining cases involved test generation or execution issues, or tests
that went beyond the scope of the reference fix.

These results show that when a bug report is judged to be a semantic match
with the ground truth, the model can usually turn it into an F2P
test that exposes the target bug.

\textbf{Mismatches and false positives.}
A prediction that misses the target bug may be a false positive or a real bug absent from the ground truth.
RepoAudit and BugScope check predictions
outside their ground truth, but such validation is costly and has been
demonstrated only at limited scale \citep{guo2025repoaudit,guo2026bugscope}.
SWR-Bench and CodeFuse-CR-Bench compute precision from matches to ground
truth, counting mismatch predictions in the denominator
\citep{zeng2026swrbench,guo2025codefusecrbench}.
c-CRAB, CRBugBench, and AACR-Bench focus their main scores on matching against ground truth 
rather than on validating additional predictions \citep{zhang2026codereviewagentbenchmark,yang2026crbugbench,zhang2026aacrbench}.
To the best of our knowledge, similar benchmarks do not determine whether mismatch predictions
are false positives or are real bugs absent from the ground truth.

Exhaustively verifying every mismatch prediction is prohibitive at benchmark
scale. For Codit-Bench, we expect most of them to be false positives: the
source repositories are popular and well-maintained production-level projects, and the analysis
scopes are small, averaging 4.59 nodes. 
Under these conditions, we consider it unlikely that the neighborhood of the
known bug functions contains another real bug which is not fixed in the issue.
To examine this expectation, we manually reviewed 50 predictions judged to be
semantic mismatches. Of these, 46 reported nonexistent bugs, two identified
additional real bugs, and two described unusual behavior that did not count as a bug. 
Given these findings, Codit-Bench evaluates whether the target bug
in the ground truth is found, with precision serving as a supplementary
reference metric.

\textbf{Metrics.}
Each task run has one of three outcomes. A run is a \emph{pass} if it
identifies the bug in the ground truth. It is a \emph{mismatch} if it
reports one or more bugs without identifying that bug. It is a 
\emph{no-report} if it reports no bugs.
Let $N_{\mathrm{pass}}$, $N_{\mathrm{mismatch}}$, and
$N_{\text{no-report}}$ denote their counts.
With $N_{\mathrm{tasks}}=N_{\mathrm{pass}}+N_{\mathrm{mismatch}}+N_{\text{no-report}}$,
let $N_{\mathrm{reports}}=\sum_{i=1}^{N_{\mathrm{tasks}}}r_i$ be the total number of
reported predictions, where $r_i$ is the prediction count for task $i$.
Because each task contains one ground-truth bug, the pass rate
equals recall for the ground-truth bugs.
Precision is the fraction of reported predictions that correctly identify a target bug.
\[
\mathrm{Recall(PassRate)}=\frac{N_{\mathrm{pass}}}{N_{\mathrm{tasks}}},
\quad
\mathrm{Precision}=\frac{N_{\mathrm{pass}}}{N_{\mathrm{reports}}},
\quad
F_1=\frac{2\cdot\mathrm{Precision}\cdot\mathrm{Recall}}
{\mathrm{Precision}+\mathrm{Recall}}.
\]

\FloatBarrier
\section{Experiments}\label{experiments}

\subsection{Main Results and Analyses}\label{main-results}

We evaluate 11 LLMs from six provider families:
GPT-6.1-Sol~\cite{openaindgpt61sol}, GPT-5.6-Sol~\cite{openaindgpt56sol},
GPT-5.6-Terra~\cite{openaindgpt56terra}, GPT-5.6-Luna~\cite{openaindgpt56luna},
Claude-Opus-5~\cite{anthropic2026opus5}, DeepSeek-v4.1-Flash~\cite{deepseekai2026v41flash},
DeepSeek-v4-Flash~\cite{deepseek2026v4}, DeepSeek-v4-Pro~\cite{deepseek2026v4},
Qwen-3.8-Flash~\cite{alibabacloud2026recommendedmodels}, GLM-5.3-Flash~\cite{zaindglm53flash},
and Kimi-K3~\cite{moonshotaindkimik3}.
Model-level performance statistics use the same 516 benchmark tasks
for all 11 models.

\begin{table}[!htbp]
\centering
\small
\setlength{\tabcolsep}{2.5pt}
\caption{Results on 516 benchmark tasks (per column, best 3 in red and worst 3 in green).}\label{tbl:main-outcomes}
\begin{tabularx}{\linewidth}{c*{6}{>{\centering\arraybackslash}X}}
\toprule
Model & Rec.(PassRate) & Prec. & F1 & Avg. Steps & Avg. Tokens & Avg. Cost \\
\midrule
Claude-Opus-5 & \textcolor{red!80!black}{48.06} & \textcolor{red!80!black}{52.43} & \textcolor{red!80!black}{50.15} & 14.07 & 519K & \textcolor{green!50!black}{\$2.118} \\
GPT-6.1-Sol & \textcolor{red!80!black}{43.99} & 27.19 & \textcolor{red!80!black}{33.60} & \textcolor{red!80!black}{7.28} & \textcolor{red!80!black}{85K} & \$0.184 \\
DeepSeek-v4.1-Flash & \textcolor{red!80!black}{34.88} & \textcolor{red!80!black}{36.89} & \textcolor{red!80!black}{35.86} & 29.30 & \textcolor{green!50!black}{1,598K} & \textcolor{red!80!black}{\$0.081} \\
GPT-5.6-Sol & 31.01 & 23.85 & 26.96 & 7.86 & 146K & \textcolor{green!50!black}{\$0.585} \\
Qwen-3.8-Flash & 25.19 & \textcolor{red!80!black}{37.68} & 30.20 & \textcolor{green!50!black}{36.62} & \textcolor{green!50!black}{1,648K} & \$0.114 \\
DeepSeek-v4-Pro & 22.09 & 22.98 & 22.53 & \textcolor{green!50!black}{33.95} & 1,427K & \$0.250 \\
Kimi-K3 & 21.51 & 29.60 & 24.92 & 22.82 & 890K & \textcolor{green!50!black}{\$0.954} \\
GPT-5.6-Terra & 16.86 & \textcolor{green!50!black}{16.29} & 16.57 & \textcolor{red!80!black}{7.36} & \textcolor{red!80!black}{131K} & \$0.108 \\
GPT-5.6-Luna & \textcolor{green!50!black}{15.31} & \textcolor{green!50!black}{15.52} & \textcolor{green!50!black}{15.41} & \textcolor{red!80!black}{7.09} & \textcolor{red!80!black}{101K} & \textcolor{red!80!black}{\$0.009} \\
DeepSeek-v4-Flash & \textcolor{green!50!black}{13.18} & \textcolor{green!50!black}{22.30} & \textcolor{green!50!black}{16.57} & \textcolor{green!50!black}{34.07} & \textcolor{green!50!black}{1,648K} & \$0.214 \\
GLM-5.3-Flash & \textcolor{green!50!black}{12.02} & 22.55 & \textcolor{green!50!black}{15.68} & 23.96 & 915K & \textcolor{red!80!black}{\$0.060} \\
\bottomrule
\end{tabularx}
\end{table}

\textbf{Overall performance.}
The 11 models achieved
pass rates of 12.02--48.06\%, a mean of 25.83\% (Table~\ref{tbl:main-outcomes}).
Claude-Opus-5 found 248 target bugs, followed by GPT-6.1-Sol with
227 and DeepSeek-v4.1-Flash with 180, so the leading model still missed 268
tasks (51.94\%). All 11 models passed fewer than half of the tasks.
The 36.05-percentage-point gap between Claude-Opus-5 and GLM-5.3-Flash,
which had the lowest pass rate, shows substantial variation in bug-finding
performance across models.

\textbf{Higher pass rates do not guarantee higher precision.}
GPT-6.1-Sol had the second-highest pass rate (43.99\%), but its 835 reported
predictions yielded 227 target-bug discoveries, giving a precision of 27.19\%.
Qwen-3.8-Flash had a lower pass rate (25.19\%) but higher precision (37.68\%),
finding 130 target bugs among 345 reports.
Qwen-3.8-Flash (37.68\%) and DeepSeek-v4.1-Flash (36.89\%) ranked second and third in
precision, respectively, ahead of GPT-6.1-Sol despite their lower pass rates. 
Claude-Opus-5 led both pass rate (48.06\%) and precision (52.43\%),
finding 248 target bugs among 473 reports.

\textbf{Steps, token use, and cost.}
Models that took more steps or used more tokens did not always achieve higher pass rates (Table~\ref{tbl:main-outcomes}).
GPT-6.1-Sol averaged 7.28 steps and 85K tokens per task,
compared with DeepSeek-v4.1-Flash's 29.30 steps and 1,598K tokens.
On the same 516 tasks with complete usage records for both models,
GPT-6.1-Sol found 47 more targets despite using fewer steps and tokens.

Among runs with reported predictions, passing runs averaged
14.95 steps, compared with 16.55 for mismatch runs. For eight of the 11 models, passing runs averaged fewer steps
than mismatch runs. For example, Claude-Opus-5 averaged
10.82 steps on passing runs and 18.96 on mismatch runs; Qwen-3.8-Flash averaged
26.29 and 33.06, respectively. GPT-5.6-Sol, GPT-5.6-Luna, and DeepSeek-v4-Pro
showed the reverse pattern. Together, these observations suggest that greater reasoning effort,
as measured by step counts and token use, offered no consistent
benefit for bug finding in our evaluations.

\begin{wrapfigure}{r}{0.5\textwidth}
\centering
\includegraphics[width=\linewidth]{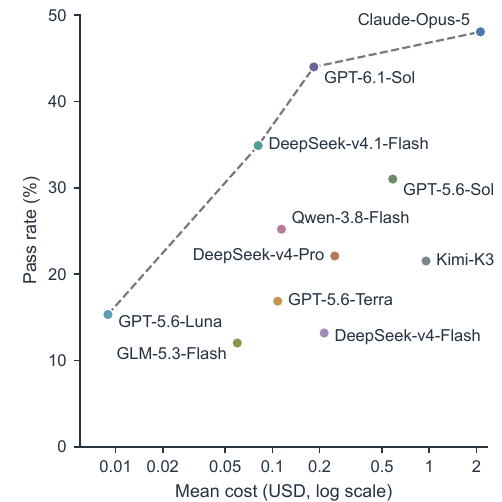}
\caption{Pass rate versus mean cost.}\label{fig:cost-pass-rate}
\Description{Scatter plot for 11 models. Claude-Opus-5 has the highest
pass rate and highest mean cost. GPT-6.1-Sol and DeepSeek-v4.1-Flash
combine relatively high pass rates with lower costs. A dashed line connects
the four models on the Pareto frontier from GPT-5.6-Luna to Claude-Opus-5.}
\end{wrapfigure}

Cost also varied substantially across models (Figure~\ref{fig:cost-pass-rate}).
Despite using fewer tokens, GPT-6.1-Sol had a higher mean cost
than DeepSeek-v4.1-Flash (\$0.184 versus \$0.081), reflecting differences in
model prices and cache discounts. Claude-Opus-5 had the highest pass rate
and the highest mean cost (\$2.118). GPT-5.6-Luna had the lowest mean cost
(\$0.009), with a 15.31\% pass rate. Thus, model selection involves a
trade-off between bug-finding performance and cost.

\begin{figure}[H]
\centering
\includegraphics[width=\linewidth]{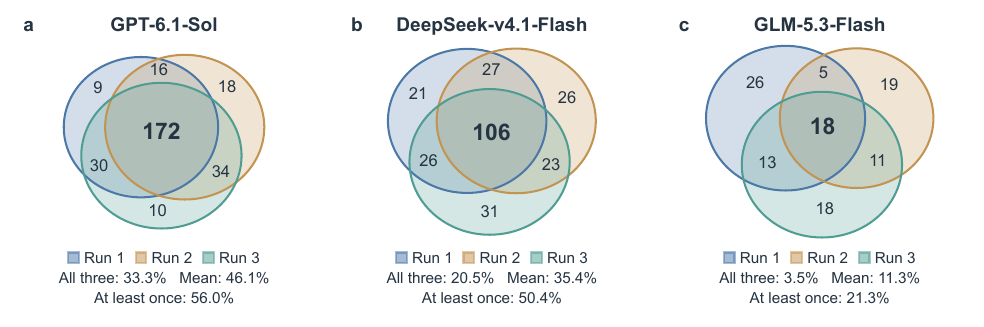}
\caption{Overlap of passing tasks across three runs on all 516 tasks.}
\label{fig:stability}
\Description{Three Venn diagrams, each comparing three runs.
GPT-6.1-Sol passes 172 tasks in every run and 289 at least once; it never
passes 227. DeepSeek-v4.1-Flash passes 106 tasks in every run and 260 at least
once, and never passes 256. GLM-5.3-Flash passes 18 tasks in every run
and 110 at least once, and never passes 406.}
\end{figure}

\textbf{Stability and coverage across runs.}
Complete repeated evaluations are available for GPT-6.1-Sol,
DeepSeek-v4.1-Flash, and GLM-5.3-Flash, with three runs per model on all
516 tasks (Figure~\ref{fig:stability}). Run~1 is the primary run reported in
Table~\ref{tbl:main-outcomes}; runs~2 and~3 are repeated evaluations.
Within each model, the highest and lowest run-level pass rates differed
by 1.16--3.68 percentage points, while 17.83--29.84\% of tasks changed
pass/fail status across runs. Although the bugs found differed across runs,
overall benchmark scores remained stable. Some tasks failed in one run but passed in another. The fraction of
tasks passed at least once across three runs exceeded each model's mean
single-run pass rate by 9.95--14.99 percentage points
(Figure~\ref{fig:stability}).

\textbf{Pass rates are lower on larger call graphs.}
All 11 models had lower pass rates on graphs
with at least eight nodes than on graphs with fewer than eight nodes.
Claude-Opus-5's pass rate decreased from 52.46\% (224/427) to 26.97\% (24/89).
GPT-6.1-Sol's pass rate decreased from 46.84\% (200/427) to 30.34\% (27/89).
DeepSeek-v4-Pro's pass rate decreased from 25.76\% (110/427) to 4.49\% (4/89).
Even on the 161 tasks with only one node, the 11 models
correctly found the target bug in just 33.54\% of runs (594/1,771).

The drop in pass rate from smaller to larger call graphs varied across models
(Table~\ref{tbl:graph-pass-rate}). For the four models shown, we measured
\emph{decline} as the mean pass rate of the first two graph-size
groups minus that of the last two. GPT-5.6 models showed
smaller declines (13.84 and 10.02 percentage points) than DeepSeek models (18.03 and 21.08). These differences also changed
the models' relative rankings. DeepSeek-v4.1-Flash ranked first among the
four models on graphs with three to seven nodes, passing 34.57\%
(65/188) of tasks. On graphs with at least 11 nodes, it ranked second,
passing 16.67\% (9/54). GPT-5.6-Sol was comparatively stable over the
same comparison, decreasing from 29.79\% (56/188) to 18.52\% (10/54).

One possible explanation is that larger graphs require models to track
behavior across more operations and function interactions. Competing call
paths may make it harder to follow the causal chain from trigger
conditions to faulty behavior. Sections~\ref{reasoning-patterns} and~\ref{failure-analysis} examine this further.

\begin{table}[!htbp]
\centering
\small
\begin{minipage}[t]{0.50\linewidth}
\vspace{0pt}
\setlength{\tabcolsep}{2pt}
\caption{Pass rates by call graph size.}
\label{tbl:graph-pass-rate}
\begin{tabular*}{\linewidth}{@{\extracolsep{\fill}}lrrrr@{}}
\toprule
& \multicolumn{2}{c}{GPT-5.6} & \multicolumn{2}{c}{DeepSeek} \\
Nodes & Sol & Luna & v4.1-Flash & v4-Pro \\
\midrule
1--2 & 36.40 & 17.15 & 41.00 & 29.29 \\
3--7 & 29.79 & 17.02 & 34.57 & 21.28 \\
8--10 & 20.00 & 8.57 & 22.86 & 2.86 \\
$\geq11$ & 18.52 & 5.56 & 16.67 & 5.56 \\
\midrule
Decline & 13.84 & 10.02 & 18.03 & 21.08 \\
\bottomrule
\end{tabular*}
\end{minipage}\hfill
\begin{minipage}[t]{0.44\linewidth}
\vspace{0pt}
\captionsetup{type=table}
\setlength{\tabcolsep}{3pt}
\caption{Pass rates by difficulty.}
\label{tbl:difficulty-pass-rates}
\begin{tabular*}{\linewidth}{@{\extracolsep{\fill}}lrr@{}}
\toprule
Difficulty & Tasks & Pass (\%) \\
\midrule
$D<1.5$ & 61 & 40.5 \\
$1.5\leq D<1.75$ & 119 & 32.8 \\
$1.75\leq D<2$ & 113 & 25.4 \\
$2\leq D<2.25$ & 102 & 25.3 \\
$2.25\leq D<2.5$ & 47 & 17.2 \\
$D\geq2.5$ & 74 & 9.3 \\
\bottomrule
\end{tabular*}
\end{minipage}
\end{table}

\textbf{Pass rates by difficulty.}
We define the overall difficulty
grade $D$ as the mean of the four difficulty grades from
Section~\ref{construction-grading}: path reachability, trigger conditions,
error observability, and reasoning complexity.
As shown in Table~\ref{tbl:difficulty-pass-rates}, mean pass rates generally decreased across the six groups, from
40.5\% to 9.3\%.

The same pattern held when examining individual tasks rather than difficulty
groups: tasks with higher difficulty grades tended to be passed by fewer models
(Spearman $\rho=-0.366$, 95\% task-bootstrap CI $[-0.437,-0.291]$).
Each of the 11 models also tended to be less successful on harder tasks, with correlations
ranging from $-0.407$ to $-0.120$.

The number of models that passed a task was negatively correlated with
each of the four difficulty dimensions. The Spearman correlation was
strongest for reasoning complexity ($\rho=-0.380$), followed by trigger
conditions ($\rho=-0.229$), error observability ($\rho=-0.193$), and
path reachability ($\rho=-0.192$).

\begin{figure}[!t]
\centering
\begin{minipage}[c]{0.42\linewidth}
\centering
\includegraphics[width=\linewidth]{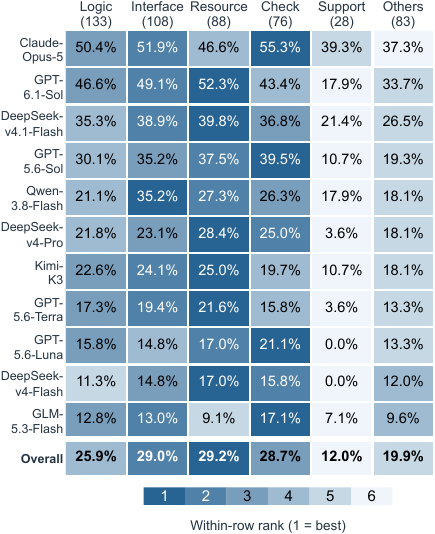}
\end{minipage}\hfill
\begin{minipage}[c]{0.54\linewidth}
\centering
\includegraphics[width=\linewidth]{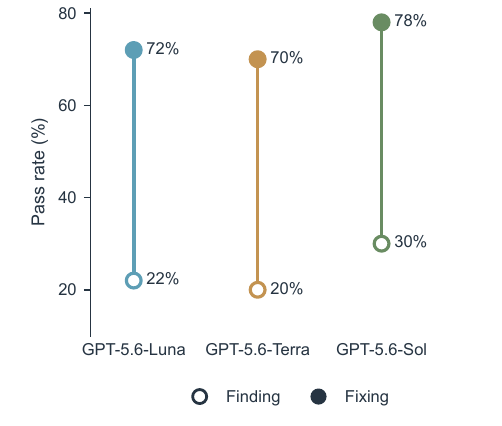}
\end{minipage}

\medskip
\begin{minipage}[t]{0.42\linewidth}
\caption{Pass rates by category.}
\label{fig:model-category-ranks}
\Description{A twelve-by-six heatmap showing category pass rates for
11 individual models arranged by descending overall pass rate, followed by an
Overall row. Six discrete blue shades encode each row's category ranks,
from darkest for rank one to lightest for rank six. Percentages give the
absolute pass rates. Ranks in the Overall row are based on mean pass rates by category.
Claude-Opus-5 reaches 55.3 percent on
Check, and GPT-6.1-Sol reaches 52.3 percent on Resource. Others combines
Performance, Concurrency, and Security tasks. Overall rates range
from 12.0 percent on Support to 29.2 percent on Resource.}
\end{minipage}\hfill
\begin{minipage}[t]{0.54\linewidth}
\caption{Pass rates for bug finding and bug fixing.}
\label{fig:finding-fixing}
\Description{Three vertical lines connect finding and fixing pass rates
for GPT-5.6-Luna, GPT-5.6-Terra, and GPT-5.6-Sol. Finding rates are 22, 20, and
30 percent; recorded fixing rates are 72, 70, and 78 percent.
Each percentage is based on 50 tasks. Higher pass rates appear higher on the axis.}
\end{minipage}
\end{figure}

\textbf{Model strengths vary by bug category.}
Each cell in Figure~\ref{fig:model-category-ranks} reports the percentage
of tasks passed by a model within a category. Color encodes category rank within each row,
with darker shades indicating higher-ranked categories. For this comparison, we pool Performance
($28$), Concurrency ($41$), and Security ($14$) into Others
($83$), using their combined pass and task counts. The bottom Overall row
averages category pass rates equally across all 11 models.

Resource had the highest mean pass rate (29.2\%), followed by Interface
(29.0\%), Check (28.7\%), and Logic (25.9\%).
Models differed in their relative category strengths.
Claude-Opus-5 achieved its highest pass rates on Check (55.3\%), whereas GPT-6.1-Sol performed best on Resource (52.3\%). Within the DeepSeek family,
DeepSeek-v4.1-Flash had its highest rates on Resource and Interface,
whereas DeepSeek-v4-Pro performed best on Resource and Check.
Cross-model comparisons also depended on category:
Qwen-3.8-Flash tied GPT-5.6-Sol on Interface (35.2\%) but scored lower on Resource (27.3\% versus 37.5\%).
Thus, overall pass rates conceal differences in models' relative category
strengths, and different models may be good at finding different types of bugs.

\FloatBarrier
\textbf{Models find different subsets of bugs.}
Across the 11 models' primary runs, at least one
model passed 358 of 516 tasks (69.38\%), 110 more tasks than the
best-performing model (248 tasks, 48.06\%). Even GPT-5.6-Luna and GLM-5.3-Flash passed four
tasks and one task, respectively, that no other model passed.
Thus, lower overall scores did not imply that a model's successful
tasks were a subset of those of higher-scoring models.

\FloatBarrier

\textbf{Effect of specifications.}
To test the contribution of specifications to bug finding,
we removed them while keeping the codebase, call graph, and evaluation
protocol the same. DeepSeek-v4.1-Flash's pass rate fell from
34.88\% (180/516) to 27.52\% (142/516). Among tasks that passed only with the 
specification, 63.3\% had specifications that stated a behavioral requirement violated by the target bug, 
and 78.5\% had specifications that provided system semantics or domain knowledge needed to identify it.
In Django issue \#31154, the specification stated that
templates should be able to access model-choice enum members, an
expectation that cannot be inferred from the call graph and documentation.
The model located the faulty function in both runs, but identified
the error only when the specification was present.

\subsection{Bug Finding versus Bug Fixing}\label{analysis-and-study}

The evaluated models achieve higher scores on
the original SWE-bench and SWE-Bench Pro than on Codit-Bench.
However, the evaluations use different task sets, so their scores are not
directly comparable. To compare finding
and fixing on the same bugs, we reproduced bug-fixing runs for
three GPT-5.6 models on 50 SWE-Bench Pro cases.
For each fixing run, models received the original problem statement, 
explicit requirements, and task instructions, and could edit code and run tests.

\textbf{Fixing success does not imply finding success.}
Across the 50 paired tasks, fixing pass rates exceeded finding pass rates
by 50, 50, and 48 percentage points for GPT-5.6-Luna,
GPT-5.6-Terra, and GPT-5.6-Sol, respectively
(Figure~\ref{fig:finding-fixing}). Among successful fixes, 27/36 (75\%),
30/35 (86\%), and 29/39 (74\%), respectively, involved bugs that the models failed
to find without the report. Conversely, each model found but failed to
fix only two to five bugs. These results show that successful bug fixing
does not ensure successful bug finding when the report is unavailable.
To understand this gap, we compared finding and fixing across
all 50 selected tasks and examined model traces.

\textbf{Bug reports provide localization cues.}
In 45/50 tasks (90\%), fixing inputs provide symptoms,
failure paths, or branch-specific cues that constrain the investigation
target.
In finding tasks, models receive a call graph
and a behavioral specification, but must determine which path
and input expose a defect.

\textbf{Bug reports expose triggers that finding runs must infer.}
In 42/50 tasks (84\%), the fixing inputs state difficult triggers and cross-function constraints that a finding run must first infer.
For example, the report for Ansible issue \#84731 identifies a Kerberos
authentication failure triggered when the \texttt{kinit} child process
uses a file descriptor beyond the range supported.
A static finding run must instead reconstruct the relevant trigger and interaction from code
and general contracts before it can identify the defect.

\textbf{Fixing benefits from implementation guidance and execution feedback.}
In 37/50 tasks (74\%), fixing inputs prescribe a concrete implementation
strategy. Execution feedback can then expose errors in a candidate patch
and guide its revision. In Ansible \#69848, the requirements called for
a new step to mark a group of tasks as complete. When GPT-5.6-Terra tested its
fix, the error message pointed to a function call it had added.
It removed the call and ran the same test again without error.
Implementation guidance narrows repair choices and execution feedback
directs corrections; finding requires models to work out what is wrong
and why from the code.

\textbf{Summary.}
These results support the conclusion that, under the evaluated workflows,
finding an unknown bug was more difficult than fixing a reported bug.
Fixing benefits from localization cues, explicit triggers, and implementation guidance with execution feedback.

\subsection{From Code Inspection to Bug Prediction}\label{code-inspection-to-diagnosis}

\begin{wrapfigure}{r}{0.5\textwidth}
\centering
\includegraphics[width=\linewidth]{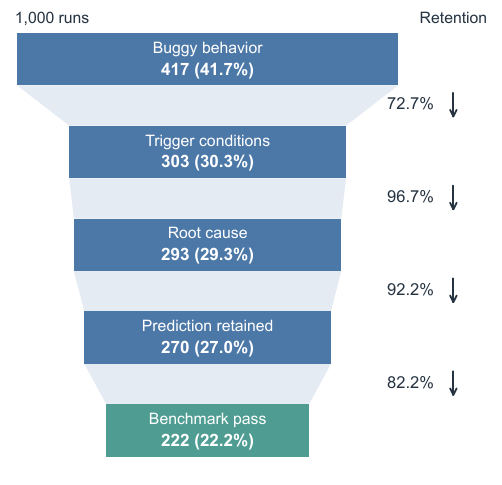}
\caption{Bug prediction funnel.}
\label{fig:diagnosis-funnel}
\Description{Five cumulative bars show 417 runs recognizing buggy behavior,
303 also constructing trigger conditions, 293 also explaining root causes,
270 also retaining the bug prediction, and 222 also passing the benchmark
(22.2 percent of the 1,000 sampled runs). Conditional retention rates are
72.7, 96.7, 92.2, and 82.2 percent.}
\end{wrapfigure}

We randomly sampled 1,000 runs, including both
passing and failing runs. Then we assessed the logged reasoning and final
predictions against the ground truth.
Figure~\ref{fig:diagnosis-funnel} shows the number of runs meeting all criteria up to each
stage, with retention rates relative to the preceding group.

\textbf{Reading target code did not ensure bug recognition.}
We searched tool calls and their returned code in the run logs for target
files and functions, then checked whether the code showed the faulty
operation or missing step in every target function.
This confirmed that 99.3\% of runs read the buggy code, reflecting the
prompt's requirement to read all functions in the call graph.
Despite this high coverage, only 417 runs (41.7\%) identified the target's
incorrect behavior. CRBugBench found a similar gap between inspecting the
defective file and reporting the bug in pull-request review
\citep{yang2026crbugbench}. In Codit-Bench, this gap persists when models
inspect a buggy snapshot with a supplied call graph.

\textbf{Constructing trigger conditions remained a key gap.}
A valid trigger required an input, configuration, or state that could occur and
cause the target failure. A root-cause explanation had to link a faulty
operation or missing step to that failure.
No execution was required, but the model had to show how the
trigger conditions could arise.
Of the 417 runs that recognized the incorrect behavior, 303 (72.7\%)
constructed trigger conditions, representing a 27.3\% drop.
Among those 303 runs, 293 (96.7\%) also explained the root cause.
Thus, identifying trigger conditions was more difficult than explaining
the root cause once those conditions were found.

\textbf{Correct reasoning did not always lead to a passing prediction.}
Of the 293 runs that identified the incorrect behavior, constructed trigger conditions, and explained the root cause, 270 (92.2\%)
kept the prediction in the final report.
In the other 23 runs, the prediction was discarded.
Trace analysis showed that models dismissed triggers as unlikely or viewed the behavior as intended.
Of the 270 runs that retained their predictions, 222 (82.2\%) passed the benchmark.
The other 48 had a function mismatch: 46 reported only a subset
of the faulty functions and two reported additional non-faulty functions.

\FloatBarrier
\subsection{Reasoning Patterns in Strong versus Weak Models}\label{reasoning-patterns}\nopagebreak[4]

We compared a strong model group (Claude-Opus-5, GPT-6.1-Sol, and
DeepSeek-v4.1-Flash) with a weak model group (GPT-5.6-Luna, GLM-5.3-Flash, and
DeepSeek-v4-Flash), using the pass rates in
Table~\ref{tbl:main-outcomes}.
We selected all 30 tasks where every strong model passed and every weak
model failed. We reviewed the saved traces and prediction lists against the
ground truth for all 180 runs (90 per group).
The largest gaps were in connecting code to system and domain semantics and
tracing state across functions or objects (Table~\ref{tbl:reasoning-patterns}).

\textbf{Inferring non-obvious boundary conditions.}
Evidence for the target bug's non-obvious trigger conditions appeared in
65/90 strong runs (72.2\%), compared with 9/90 weak runs (10.0\%).
These conditions included special values or unusual program states overlooked
when analyzing common execution paths.

\textbf{Tracing state across functions and objects.}
Target-relevant cross-function or cross-object evidence appeared in
76/90 strong runs (84.4\%), compared with 9/90 weak runs (10.0\%).
These explanations traced how state or metadata produced by one function or
object was used by another and led to the bug.

\textbf{Connecting code behavior to system and domain semantics.}
Evidence connecting code behavior to the system and domain semantics needed to
explain the target bug appeared in 77/90 strong runs (85.6\%), compared with
9/90 weak runs (10.0\%). These connections included schema consistency,
protocol behavior, and mathematical correctness.
In scikit-learn \#14709, GPT-6.1-Sol and DeepSeek-v4.1-Flash applied a
machine-learning correctness constraint: scoring must compare predicted and
reference labels using the same representation.
Training used numeric indices, whereas \texttt{predict} returned original labels,
potentially causing scoring errors.
GPT-5.6-Luna instead focused on the apparent purpose of binning without connecting it to the domain semantics.

\begin{table}[!htbp]
\centering
\small
\setlength{\tabcolsep}{3pt}
\begin{minipage}[t]{0.52\linewidth}
\vspace{0pt}
\caption{Reasoning patterns by model group.}
\label{tbl:reasoning-patterns}
\begin{tabular*}{\linewidth}{@{\extracolsep{\fill}}lrr@{}}
\toprule
Reasoning pattern & Strong & Weak \\
\midrule
Non-obvious triggers & 72.2\% & 10.0\% \\
State across functions or objects & 84.4\% & 10.0\% \\
System and domain semantics & 85.6\% & 10.0\% \\
Concrete counterexamples & 67.8\% & 4.4\% \\
\bottomrule
\end{tabular*}
\end{minipage}\hfill
\begin{minipage}[t]{0.45\linewidth}
\vspace{0pt}
\captionsetup{type=table}
\caption{Observations on why models fail.}
\label{tbl:failure-audit}
\begin{tabular*}{\linewidth}{@{\extracolsep{\fill}}lr@{}}
\toprule
Observation & Tasks \\
\midrule
Combined trigger conditions & 74.4\% \\
Effects across stages or operations & 61.6\% \\
Unreported (near-)correct predictions & 9.3\% \\
\bottomrule
\end{tabular*}
\end{minipage}
\end{table}

\textbf{Constructing concrete counterexamples.}
Concrete counterexamples for the target bug appeared in 61/90 strong runs
(67.8\%), compared with 4/90 weak runs (4.4\%).
These counterexamples specified an input, configuration, or operation sequence
and derived a result contradicting the required behavior.
In Django \#34272, GPT-6.1-Sol
showed that \texttt{floatformat("0.00", 0)} computes a Decimal context
precision of zero and raises \texttt{ValueError} instead of returning \texttt{"0"}.
None of the three weak models identified this counterexample.

\FloatBarrier
\subsection{Failure Patterns on Difficult Tasks}\label{failure-analysis}

Using the evaluation results for the same 11 models as in Section~\ref{main-results}, we selected tasks
on which at least nine models failed, yielding 281 of 516 tasks
(54.5\%) across 36 repositories. Of these, 158 had no passing model, 63 had
one, and 60 had two. We reviewed the trigger conditions and causal
explanations for these tasks and screened agent logs.
Table~\ref{tbl:failure-audit} summarizes the findings.

\textbf{Missing combinations of trigger conditions.}
In 209/281 tasks (74.4\%), the target required at least two
interacting input, configuration, or state conditions.
In Astropy \#13235, the input was both a masked array and a structured
array with multiple fields. The structured-array branch discarded the
field masks and returned before the code could construct a masked column.
All 11 models missed this interaction, with seven \emph{mismatch} and
four \emph{no-report} outcomes.

\textbf{Failing to trace downstream effects.}
In 173 tasks (61.6\%), the target involved at least three causal
transitions across processing stages, or involved state carried into later
operations. Some tasks depended on state surviving across calls, iterations, builds, or lifecycle
changes, and others involved propagation through multiple
consumers before the failure became visible.
In Teleport \#6474, an upstream event backlog delayed lease updates, 
causing downstream expiration checks to remove entries with valid leases.
All 11 models missed this link.

\textbf{Failing to report a correct or near-correct prediction.}
Across at least 26 tasks (9.3\%), models considered a correct or near-correct
bug prediction in 32 failed runs but did not include it in their final reports.
Some near-correct predictions were ruled out through incorrect reasoning,
while others were left unreported when models reached the step limit.
In Tutanota \#4714, DeepSeek-v4-Flash noticed that the system kept track of old 
events after a user left a group, but dismissed this as harmless and left it out of its report. 

\FloatBarrier
\section{Limitations and Threats to Validity}\label{limitations}

\textbf{Data contamination.}
Public benchmarks may overlap with model training data
\citep{riddell2024contamination,badertdinov2025swerebench}, so recent LLMs may
recall the issues and fixes.
Codit-Bench repurposes the original bug-fixing tasks for bug finding. The
evaluation instructs models to find the unknown bug entirely through code analysis
and reasoning rather than recalling historical fixes.
Future releases can rerun the automated pipeline on newly resolved bugs to
reduce reliance on historical tasks.

\textbf{Randomness in scope and specification construction.}
Although call relationships are extracted deterministically, LLMs infer
bug-triggering conditions and generate specifications
(Sections~\ref{construction-graph} and~\ref{construction-specification}).
Rerunning these LLM steps can yield different call
graphs and specifications, so the task's difficulty may change. Within a fixed benchmark release, all evaluated
models receive the same scope and specification for each task, preserving
a common basis for comparison.

\textbf{Ground-truth validation coverage.}
Some issues and pull requests have no regression tests, thus cannot be validated by the construction pipeline (Section~\ref{construction-collect}).
For these tasks, the quality of the analysis depends in part on the capabilities of the LLM used.

\FloatBarrier
\section{Conclusion}\label{conclusion}

Codit-Bench evaluates LLMs' ability to find bugs in code auditing.
Even with a bounded analysis scope and a behavioral specification, the evaluated
models often overlook incorrect behavior in code they inspect. Further analyses
trace where runs fall short from code inspection to bug reporting and why models
miss bugs. Researchers can also use the benchmark to
assess how effectively different code auditing methods find bugs.

\FloatBarrier
\section*{Data Availability}

Dataset: \url{https://huggingface.co/datasets/FM-Agent/Codit-Bench}.\\
Code: \url{https://github.com/fmagent-project/Codit-Bench}.\\
Web: \url{https://fm-agent.ai/codit_bench}.

\bibliographystyle{ACM-Reference-Format}
\bibliography{Codit-Bench}

\end{document}